\documentclass[prd,,amsmath,amssymb,showpacs,superscriptaddress,floatfix,nofootinbib,10pt]{revtex4-2}
\usepackage[T1]{fontenc}
\usepackage{newtxtext}
\usepackage{bm,graphicx,booktabs,microtype,xcolor}
\usepackage[colorlinks=false, citebordercolor=green]{hyperref}
\allowdisplaybreaks[1]
\usepackage{array}
\usepackage{placeins}
\usepackage{orcidlink}
\graphicspath{{figures/}}
\newcommand{\dd}{\mathrm d}
\newcommand{\Lc}{\Lambda_c^+}
\newcommand{\MC}{M_{\Lambda_c}}
\newcommand{\CC}{\mathcal C}

\begin{document}

\author{Jia-Xin Lin\,\orcidlink{https://orcid.org/0009-0006-6382-1035}}
\affiliation{School of Physics and Electronic Information, Guangxi Minzu University, Nanning 530006, China}%

\author{Jing Song\orcidlink{0000-0003-3789-7504}}
\email[]{Song-Jing@buaa.edu.cn}
\affiliation{Center for Theoretical Physics, School of Physics and Optoelectronic Engineering, Hainan University, Haikou 570228, China}

\title{Final-state interactions in $\Lambda_c^+\to\Lambda K^+\eta$ and $\Lambda_c^+\to\Lambda K^+\pi^0$}
\date[]{}

\begin{abstract}
We study the decays $\Lambda_c^+\to\Lambda K^+\eta$ and
$\Lambda_c^+\to\Lambda K^+\pi^0$ using internal and external weak
emission followed by 
{coupled-channel final-state
interactions}.
The six invariant-mass distributions in the two decay modes
are calculated and compared with the Belle and Belle II
measurements, with the production parameters determined from
different sets of invariant-mass distributions.
The calculated distributions reproduce the overall features
of the experimental spectra.
\end{abstract}

\maketitle
\raggedbottom
\section{INTRODUCTION}\label{sec:introduction}

The Belle and Belle II Collaborations have recently studied the singly
Cabibbo-suppressed decays $\Lambda_c^+\to\Lambda K^+\pi^0$ and
$\Lambda_c^+\to\Lambda K^+\eta$, reporting the first  observation of
the $\Lambda_c^+\to\Lambda K^+\eta$ decay~\cite{Belle-II:2026min}. The invariant mass distributions provide an opportunity to investigate the weak production mechanisms and the final-state interactions of the produced hadrons.
In particular, these two decays provide a useful framework for investigating the contributions of internal and external weak emission, together with meson--baryon and meson--meson final-state interactions, to the decay strengths and invariant mass distributions.

Hadronic weak decays of heavy baryons provide a useful environment to
investigate these effects~\cite{Oset:2016lyh,Song:2025eko,Chen:2015sxa,Xie:2016evi,Miyahara:2016yyh,Liang:2016ydj,Pavao:2018wdf,Miyahara:2018lud,Dai:2018hqb,Wang:2020pem,Zeng:2020och,Liu:2020ajv,Wei:2021usz,Ikeno:2022jpe,Wang:2022nac,Wang:2022xqc,Liu:2023jwo,Li:2023olv,Lyu:2024qgc,Song:2024dan,Li:2025msk,Song:2025dhb,Li:2026bly,Li:2026umb,Cai:2026vnc,Zhang:2026oml}. 
The quarks produced in the weak transition form the primary hadronic states through hadronization, involving the creation of light quark--antiquark pairs from the vacuum.
The relative weights of the resulting meson--baryon channels are determined by the flavor structure and the corresponding weak-emission mechanisms. Final-state interactions between the produced hadrons modify the primary production amplitudes and contribute to the resonance and threshold structures in the invariant mass distributions. The resulting mass spectra reflect both the weak production mechanisms and the strong interactions in the final state.

The chiral unitary approach has been employed to describe low-energy hadron interactions within a coupled-channel framework. In this approach, the interactions derived from chiral Lagrangians are iterated in coupled channels to obtain unitary scattering amplitudes.
In the strangeness $S=-1$ and $S=0$ meson--baryon sectors, several low-lying baryon resonances have been described as dynamically generated states~\cite{Oset:1997it,Oset:2001cn,Jido:2003cb,Inoue:2001ip,Garcia-Recio:2002yxy}.
The chiral unitary approach also provides a successful description of light scalar meson resonances through coupled-channel meson--meson interactions~\cite{Oller:1998hw,Nieves:1998hp,Xie:2014tma,Liang:2014ama,Toledo:2020zxj,Albaladejo:2025lhn}.
In hadronic decays, the contributions from different scattering channels depend on their relative production weights.
Consequently, different production mechanisms may lead to distinct resonance contributions and invariant mass distributions in hadronic decays.

The role of these mechanisms has been illustrated in several
$\Lambda_c^+$ decays. The reaction
$\Lambda_c^+\to\pi^+\eta\Lambda$ has been studied as a source of
information on the $a_0(980)$ and $\Lambda(1670)$ through the
$\pi^+\eta$ and $\eta\Lambda$ mass
distributions~\cite{Xie:2016evi,Wang:2022nac,Duan:2024czu}.
In these studies, direct production and final-state rescattering
contribute coherently and affect the relative strengths of the
structures in the spectra. More recently, the
$\Lambda_c^+\to\bar K^0\eta p$ reaction was investigated with
internal and external weak emission and coupled-channel
meson--baryon interactions involving the $N^*(1535)$, $N^*(1650)$,
and $\Sigma(1620)$~\cite{Song:2025eko}. These results illustrate the
importance of incorporating both the hadronization weights and the two-body scattering amplitudes in the analysis of three-body weak decays.

The $\eta\Lambda$ final-state interaction plays an important role in the $\Lambda_c^+\to\Lambda K^+\eta$ decay.
The $\Lambda(1670)$ has been described as a
dynamically generated state in chiral coupled-channel studies of the
$\bar K N$, $\pi\Sigma$, $\eta\Lambda$, and $K\Xi$
channels~\cite{Oset:2001cn,Garcia-Recio:2002yxy,Duan:2024okk}.
The $\eta\Lambda$ threshold lies close to the resonance, and the corresponding invariant mass distribution is sensitive to the resonance structure of the scattering amplitude.
The $\eta\Lambda$ distribution provides information on the dynamics associated with the $\Lambda(1670)$ and the contribution of the $\eta\Lambda$ interaction to the decay amplitude.

The $\pi\Lambda$ system, with isospin $I=1$, is coupled to the isovector $\bar K N$, $\pi\Sigma$, and $\eta\Sigma$ channels. The Belle Collaboration observed structures
near the $\bar K N$ thresholds in the $\Lambda\pi^+$ and
$\Lambda\pi^-$ distributions of
$\Lambda_c^+\to\Lambda\pi^+\pi^+\pi^-$~\cite{Belle:2022ywa}.
This structure, referred to as $\Sigma^*(1430)$, was predicted in Ref.~\cite{Jido:2003cb} and has also been investigated through coupled-channel correlation functions and hadronic decay processes~\cite{Li:2024tvo,Khemchandani:2018amu,Kamiya:2016jqc,Oller:2006jw,Lutz:2001yb,Guo:2012vv,Khemchandani:2012ur,Khemchandani:2011mf,CLAS:2013rjt,Roca:2013cca}.
The $\pi^0\Lambda$ and $\eta\Lambda$ invariant mass distributions provide complementary information on the isovector and isoscalar meson--baryon interactions in the strangeness $S=-1$ sector.

The $K^+\Lambda$ channel probes the strangeness-zero meson--baryon sector. The $S$-wave interaction is coupled to $\pi N$, $\eta N$, and $K\Sigma$, which have been studied in unitarized chiral approaches~\cite{Inoue:2001ip,Sun:2019nyo}. The $K^+\Lambda$ invariant mass distributions in the two decay modes provide additional information on the meson--baryon interactions, complementing the $\eta\Lambda$ and $\pi^0\Lambda$ spectra.

The $K^+\pi^0$ and $K^+\eta$ channels probe the meson--meson interactions in the strangeness $S=1$ sector. The coupled $K\pi$--$K\eta$ interaction has been studied within the chiral unitary approach, where the scalar $K_0^*(700)$ resonance is dynamically generated~\cite{Oller:1998hw}. The role of meson--meson final-state interactions has also been investigated in the $D^0\to K^-\pi^+\eta$ decay~\cite{Toledo:2020zxj}. The $K^+\pi^0$ and $K^+\eta$ invariant mass distributions provide additional information on the meson--meson interactions, complementing the meson--baryon contributions in the present decays.

For the $\Lambda K^+X$ final states, with $X=\eta$ or $\pi^0$, the internal and external weak-emission mechanisms give rise to different production weights. The $\Lambda X$, $K^+X$, and $K^+\Lambda$ final-state interactions contribute coherently to the decay amplitude, with the remaining hadron acting as a spectator. The resonance structures associated with these interactions also contribute to other invariant mass distributions through the integration over the three-body phase space. A combined analysis of the six invariant mass distributions provides information on the weak production mechanisms and the meson--baryon and meson--meson final-state interactions.

In the present work, we study the decays
$\Lambda_c^+\to\Lambda K^+\eta$ and
$\Lambda_c^+\to\Lambda K^+\pi^0$. We start from the internal- and
external-emission sources and construct the primary final states
following the hadronization of
Ref.~\cite{Song:2025eko}.  {The final-state interactions are described by coupled-channel $S$-wave amplitudes, and the $P$-wave $K^*(892)$ contribution is included phenomenologically in the $\pi^0$ mode. All contributions are considered coherently.}  We then calculate the
six invariant mass distributions and compare them with the
available experimental spectra.  {The direct production, external-emission, internal-emission, and $K^*(892)$ contributions are evaluated separately to clarify their roles in the mass distributions,} 
focusing on the $\Lambda(1670)$ and $\Sigma^*(1430)$ resonance regions, as well as the $K\Lambda$ and $K\pi$--$K\eta$ interactions.

\section{FORMALISM}\label{sec:formalism}

We consider the decays $\Lambda_c^+\to\Lambda K^+\eta$ and
$\Lambda_c^+\to\Lambda K^+\pi^0$. The decay starts with internal or
external weak emission, followed by the hadronization of the quarks
into mesons and baryons. The primary sources are constructed following
Ref.~\cite{Song:2025eko}. We then consider the final-state interactions
of the $\Lambda X$, $K^+X$, and $K^+\Lambda$ channels, where
$X=\eta$ or $\pi^0$. {The coupled-channel scattering amplitudes of the three two-body systems, together with the $K^*(892)$ contribution in the $\pi^0$ mode, are incorporated coherently into the total decay amplitude, from which the corresponding invariant-mass distributions are calculated.}

\subsection{Primary production and hadronization}
\begin{figure*}[t]
\centering
\includegraphics[width=.88\textwidth]{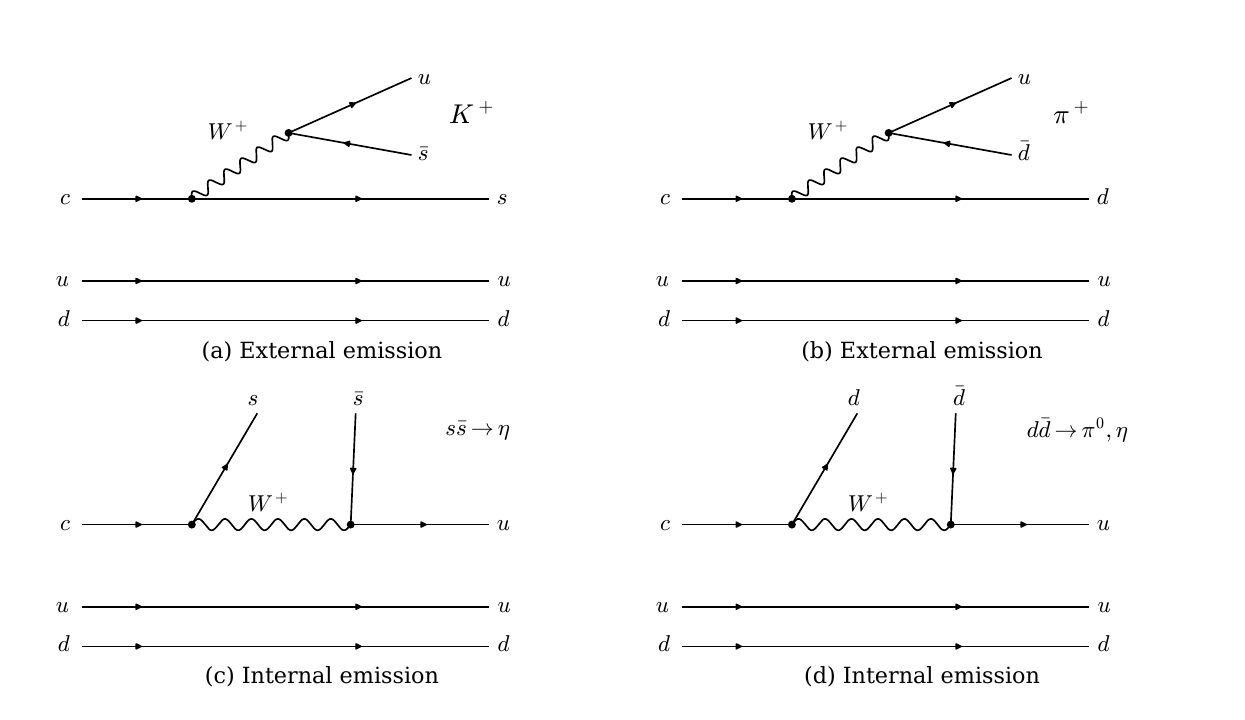}
\caption{Weak production mechanisms. Panels (a) and (b) show external
emission, with $u\bar s\to K^+$ and $u\bar d\to\pi^+$,
respectively. In panels (c) and (d), the $s\bar s$ and $d\bar d$
pairs form the meson through internal emission. The remaining
three-quark system hadronizes by the insertion of a vacuum $q\bar q$
pair.}
\label{B:fig:weak}
\end{figure*}

The weak transitions are $c\to s u\bar s$ and $c\to d u\bar d$,
with $V_{cd}^{*}V_{ud}\simeq-V_{cs}^{*}V_{us}$ \cite{ParticleDataGroup:2026mpi}. The corresponding
internal- and external-emission mechanisms are shown in
Fig.~\ref{B:fig:weak}. The weak factor and the hadronization
normalization are absorbed into a factor $\CC$, $\beta$ denotes the
relative strength of internal to external emission.

\subsubsection{Internal emission}
\begin{figure*}[t]
\centering
\includegraphics[width=.97\textwidth]{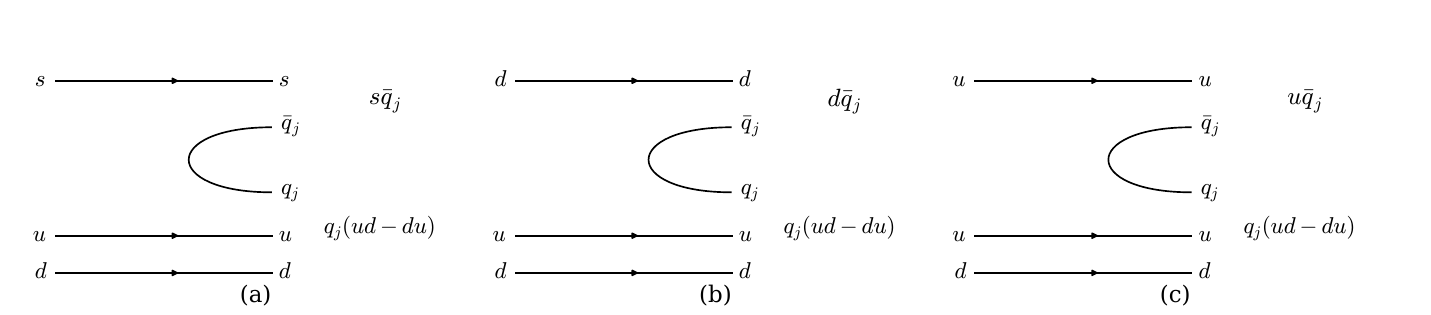}
\caption{Hadronization of the (a) $s$, (b) $d$, and (c) $u$ quarks. The vacuum-pair flavor is summed over $q_j=u,d,s$.
The quark combines with $\bar q_j$ to form a meson, while $q_j$ combines with the spectator $ud$ pair to form a baryon.}
\label{B:fig:had}
\end{figure*}

For internal emission, the $s\bar s$ or $d\bar d$ pair in Figs.~\ref{B:fig:weak}(c) and (d) forms a meson, while the remaining $uud$ quark configuration hadronizes into meson--baryon states. The initial baryon wave function
is written as~\cite{Capstick:1986ter}
\begin{equation}
 \Lambda_c^+=\frac{c(ud-du)}{\sqrt2}\,\chi_{\rm MA},
 \label{B:eq:Lcwavefunction}
\end{equation}
where $\chi_{\rm MA}$ is the mixed-antisymmetric spin wave function.
We insert a vacuum pair $u\bar u+d\bar d+s\bar s$, as shown in Fig.~\ref{B:fig:had}. We write
$P_{ij}=q_i\bar q_j$, with $(q_1,q_2,q_3)=(u,d,s)$, which written in terms of pseudoscalar-mesons reads as
\begin{equation}
 P=\begin{pmatrix}
 \dfrac{\pi^0}{\sqrt2}+\dfrac{\eta}{\sqrt3}&\pi^+&K^+\\[2pt]
 \pi^-&-\dfrac{\pi^0}{\sqrt2}+\dfrac{\eta}{\sqrt3}&K^0\\[2pt]
 K^-&\bar K^0&-\dfrac{\eta}{\sqrt3}
 \end{pmatrix}.
 \label{B:eq:P}
\end{equation}

The $\eta$ flavor convention is followed from Ref.~\cite{Song:2025eko}.
Hadronization proceeds through the creation of a light quark--antiquark pair from the vacuum between the active upper quark and the spectator $ud$ pair, as shown in Fig.~\ref{B:fig:had}. For  Fig.~\ref{B:fig:had}(c) this gives
\begin{align}
 &u(u\bar u+d\bar d+s\bar s)\frac{ud-du}{\sqrt2}\chi_{\rm MA}\nonumber\\
 &\qquad=\sum_{j=1}^{3}P_{1j}\frac{q_j(ud-du)}{\sqrt2}\chi_{\rm MA}.
 \label{B:eq:uinsertion}
\end{align}

The corresponding octet baryon components are given by~\cite{Song:2025eko}
\begin{align}
 \frac{u(ud-du)}{\sqrt2}\chi_{\rm MA}&\longrightarrow\frac{p}{\sqrt2},\nonumber\\
 \frac{d(ud-du)}{\sqrt2}\chi_{\rm MA}&\longrightarrow\frac{n}{\sqrt2},\nonumber\\
 \frac{s(ud-du)}{\sqrt2}\chi_{\rm MA}&\longrightarrow-\frac{\Lambda}{\sqrt3}.
 \label{B:eq:overlaps}
\end{align}
With these projections, the produced meson--baryon state becomes
\begin{align}
 &\left(\frac{\pi^0}{\sqrt2}+\frac{\eta}{\sqrt3}\right)\frac{p}{\sqrt2}
 +\frac{\pi^+ n}{\sqrt2}-\frac{K^+\Lambda}{\sqrt3}\nonumber\\
 &\hspace{7mm}=\frac{\pi^0p}{2}+\frac{\eta p}{\sqrt6}
 +\frac{\pi^+n}{\sqrt2}-\frac{K^+\Lambda}{\sqrt3}.
 \label{B:eq:hadronization-u}
\end{align}

The $s\bar s$ and $d\bar d$ quark pairs produced at the weak vertex contribute to the pseudoscalar meson states according to $s\bar s\to-\eta/\sqrt3$ and $d\bar d\to-\pi^0/\sqrt2+\eta/\sqrt3$, as seen in Fig.~\ref{B:fig:had}.
Combining them with Eq.~\eqref{B:eq:hadronization-u} and the relative
weak sign, we obtain the internal-emission source
\begin{align}
 \mathcal H_{\rm int}={}&\CC\beta
 \left(\frac{\pi^0}{\sqrt2}-\frac{2\eta}{\sqrt3}\right)\nonumber\\
 &\times\left(\frac{\pi^0p}{2}+\frac{\eta p}{\sqrt6}
 +\frac{\pi^+n}{\sqrt2}-\frac{K^+\Lambda}{\sqrt3}\right).
 \label{B:eq:internal}
\end{align}

\subsubsection{External emission}
For external emission, the $u\bar s$ pair in Fig.~\ref{B:fig:weak}(a) forms the $K^+$ meson, while the remaining $sud$ quark configuration hadronizes according to
\begin{align}
 &s(u\bar u+d\bar d+s\bar s)\frac{ud-du}{\sqrt2}\chi_{\rm MA}
\nonumber\\
 &\quad=\sum_{j=1}^{3}P_{3j}\frac{q_j(ud-du)}{\sqrt2}\chi_{\rm MA}\nonumber\\
 &\hspace{8mm}\longrightarrow
 \frac{K^-p}{\sqrt2}+\frac{\bar K^0n}{\sqrt2}+\frac{\eta\Lambda}{3}.
 \label{B:eq:hadronization-s}
\end{align}
In Fig.~\ref{B:fig:weak}(b), the $u\bar d$ pair forms a $\pi^+$,
and the remaining $dud$ system gives
\begin{align}
 &d(u\bar u+d\bar d+s\bar s)\frac{ud-du}{\sqrt2}\chi_{\rm MA}
\nonumber\\
 &\quad=\sum_{j=1}^{3}P_{2j}\frac{q_j(ud-du)}{\sqrt2}\chi_{\rm MA}\nonumber\\
 &\hspace{8mm}\longrightarrow\frac{\pi^-p}{\sqrt2}-\frac{\pi^0n}{2}
 +\frac{\eta n}{\sqrt6}-\frac{K^0\Lambda}{\sqrt3}.
 \label{B:eq:hadronization-d}
\end{align}
Including the relative weak sign, the external-emission source is
\begin{align}
 \mathcal H_{\rm ext}={}&\CC K^+
 \left(\frac{K^-p}{\sqrt2}+\frac{\bar K^0n}{\sqrt2}+\frac{\eta\Lambda}{3}\right)\nonumber\\
 &-\CC\pi^+\left(\frac{\pi^-p}{\sqrt2}-\frac{\pi^0n}{2}
 +\frac{\eta n}{\sqrt6}-\frac{K^0\Lambda}{\sqrt3}\right).
 \label{B:eq:external}
\end{align}

The direct production amplitudes for the two decay channels are obtained from Eqs.~\eqref{B:eq:internal} and \eqref{B:eq:external},
\begin{equation}
 t_{\rm Tree}^{(\eta)}=\frac{\CC(1+2\beta)}{3},\qquad
 t_{\rm Tree}^{(\pi)}=-\frac{\CC\beta}{\sqrt6}.
 \label{B:eq:tree}
\end{equation}

\subsection{Final-state interaction and decay amplitude}

We now obtain the decay amplitudes from the production sources and
the two-body scattering amplitudes. The final momenta are labeled
$\Lambda(p_1)$, $K^+(p_2)$, and $X(p_3)$, with $X=\eta$ or
$\pi^0$. We write $P_{ij}=p_i+p_j$ and $M_{ij}=\sqrt{P_{ij}^2}$.
The direct term and the $S$-wave rescattering contributions are summed
coherently. The $G_iT_{i,f}$ denotes the propagation of the
intermediate channel $i$, followed by the transition to the final
pair $f$.
The subscripts outside the brackets indicate the invariant masses used to evaluate the corresponding scattering amplitudes and loop functions.

\subsubsection{\texorpdfstring{$\Lambda_c^+\to\Lambda K^+\eta$}{Lambda K+ eta}}

\begin{figure*}[t]
\centering
\includegraphics[width=.99\textwidth]{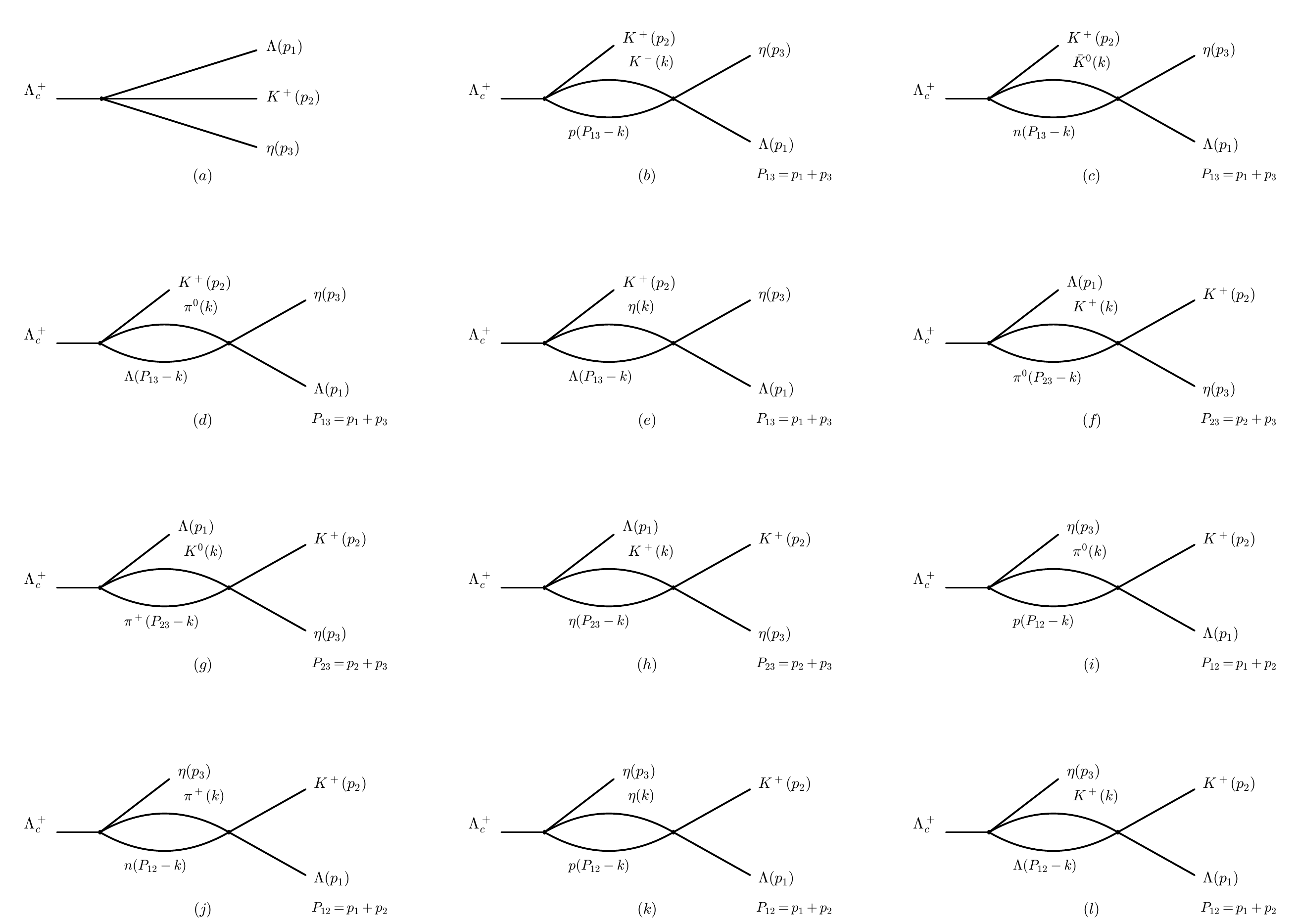}
\caption{Diagrams for $\Lc\to \Lambda K^+\eta$: (a) direct production; (b)--(e) $K^-p$, $\bar K^0n$, $\pi^0\Lambda$, and $\eta\Lambda$ rescattering into $\eta\Lambda$; (f)--(h) $K^+\pi^0$, $K^0\pi^+$, and $K^+\eta$ rescattering into $K^+\eta$; (i)--(l) $\pi^0p$, $\pi^+n$, $\eta p$, and $K^+\Lambda$ rescattering into $K^+\Lambda$.}
\label{B:fig:modelB-eta}
\end{figure*}

We first consider the $\Lambda K^+\eta$ final state. The diagrams
are shown in Fig.~\ref{B:fig:modelB-eta}. The direct term and the $\eta\Lambda$, $K^+\eta$, and $K^+\Lambda$
rescattering terms from internal emission give
\begin{align}
t_\eta^{\text {(int) }}=\mathcal{C} \beta & \left\{\frac{2}{3}+\left[\frac{2}{3} G_{\eta \Lambda} T_{\eta \Lambda, \eta \Lambda}-\frac{1}{\sqrt{6}} G_{\pi^0 \Lambda} T_{\pi^0 \Lambda, \eta \Lambda}\right]_{M_{\eta \Lambda}}\right. \nonumber \\
& +\left[-\frac{1}{\sqrt{6}} G_{K^{+} \pi^0} T_{K^{+} \pi^0, K^{+} \eta}+\frac{2}{3} G_{K^{+} \eta} T_{K^{+} \eta, K^{+} \eta}\right]_{M_{K^{+} \eta}} \nonumber \\
& +\left[\frac{2}{3} G_{K^{+} \Lambda} T_{K^{+} \Lambda, K^{+} \Lambda}-\frac{ \sqrt{2}}{3}\times2\times G_{\eta p} T_{\eta p, K^{+} \Lambda}\right. \nonumber \\
& \left.\left.\quad-\sqrt{\frac{2}{3}} G_{\pi^{+} n} T_{\pi^{+} n, K^{+} \Lambda}-\frac{1}{2 \sqrt{3}} G_{\pi^0 p} T_{\pi^0 p, K^{+} \Lambda}\right]_{M_{K^{+} \Lambda}}\right\} .
\label{B:eq:eta-int}
\end{align}
The corresponding external-emission contribution is
\begin{align}
t_\eta^{(\text {ext })}=\mathcal{C} & \left\{\frac{1}{3}+\left[\frac{1}{3} G_{\eta \Lambda} T_{\eta \Lambda, \eta \Lambda}\right.\right. 
 \left. +\frac{1}{\sqrt{2}} G_{K^{-} p} T_{K^{-} p, \eta \Lambda}+\frac{1}{\sqrt{2}} G_{\bar{K}^0 n} T_{\bar{K}^0 n, \eta \Lambda}\right]_{M_{\eta \Lambda}} \nonumber \\
& +\left[\frac{1}{\sqrt{3}} G_{K^0 \pi^{+}} T_{K^0 \pi^{+}, K^{+} \eta}+\frac{1}{3} G_{K^{+} \eta} T_{K^{+} \eta, K^{+} \eta}\right]_{M_{K^{+} \eta}} \nonumber \\
& \left.+\left[\frac{1}{3} G_{K^{+} \Lambda} T_{K^{+} \Lambda, K^{+} \Lambda}-\frac{1}{\sqrt{6}} G_{\pi^{+} n} T_{\pi^{+} n, K^{+} \Lambda}\right]_{M_{K^{+} \Lambda}}\right\} .
\label{B:eq:eta-ext}
\end{align}
In Eqs.~\eqref{B:eq:eta-int} and \eqref{B:eq:eta-ext}, the brackets correspond to the $\eta\Lambda$, $K^+\eta$, and $K^+\Lambda$  rescattering contributions, 
%
%
The factor of two in the $\eta p$ term arises from the two identical $\eta$ mesons in the primary $\eta\eta p$ state, resulting in two equivalent contributions to the $\eta p$ rescattering amplitude.

Summing these contributions, the total decay amplitude is

\begin{equation}
t_\eta=
 t_\eta^{(\mathrm{ext})}
+t_\eta^{(\mathrm{int})}.
\label{B:eq:totaleta}
\end{equation}

\subsubsection{\texorpdfstring{$\Lambda_c^+\to\Lambda K^+\pi^0$}{Lambda K+ pi0}}

\begin{figure*}[t]
\centering
\includegraphics[width=.99\textwidth]{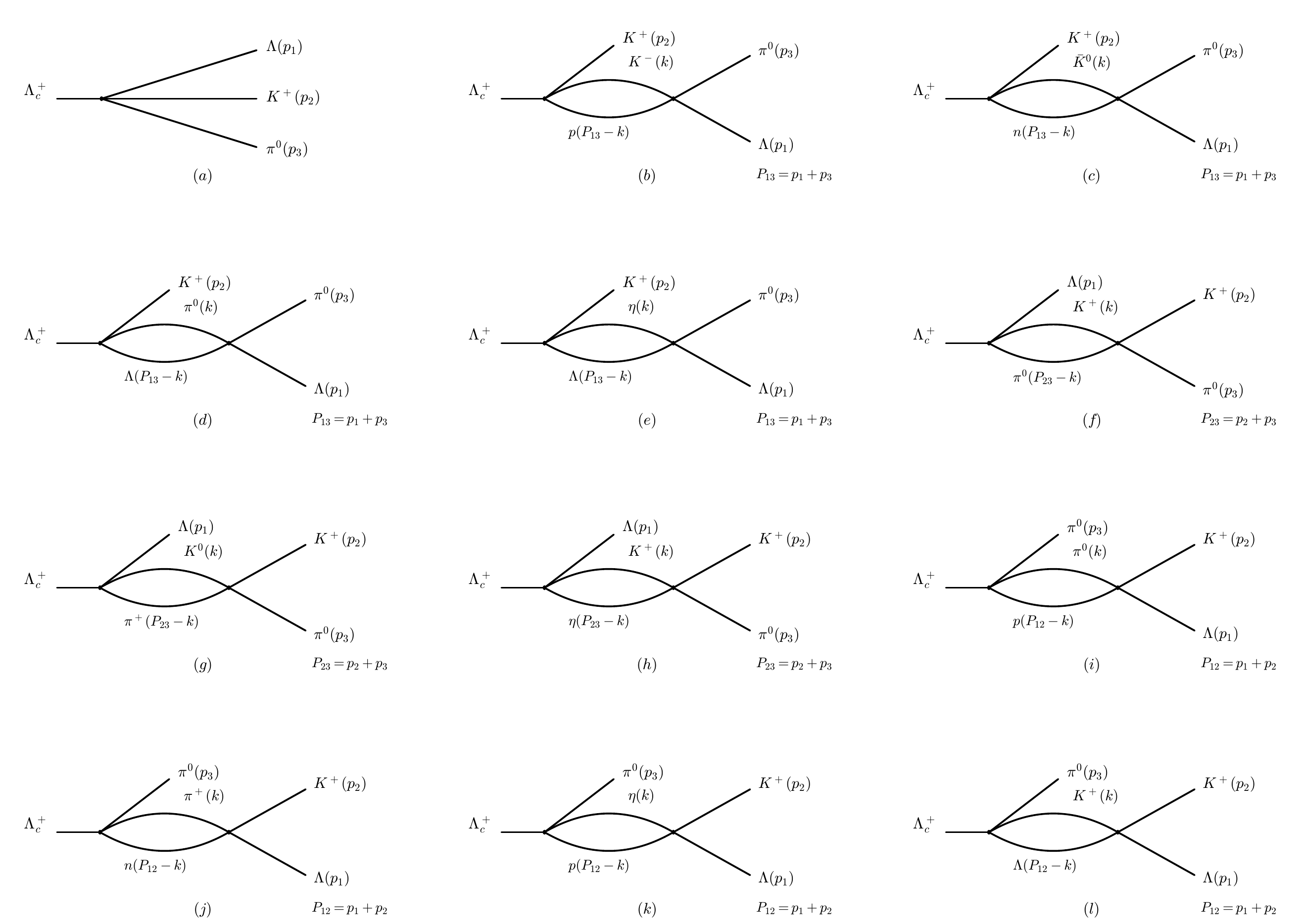}
\caption{Diagrams for $\Lc\to \Lambda K^+\pi^0$: (a) direct production; (b)--(e) $K^-p$, $\bar K^0n$, $\pi^0\Lambda$, and $\eta\Lambda$ rescattering into $\pi^0\Lambda$; (f)--(h) $K^+\pi^0$, $K^0\pi^+$, and $K^+\eta$ rescattering into $K^+\pi^0$; (i)--(l) $\pi^0p$, $\pi^+n$, $\eta p$, and $K^+\Lambda$ rescattering into $K^+\Lambda$.}
\label{B:fig:modelB-pi}
\end{figure*}

For the $\Lambda K^+\pi^0$ final state, the diagrams are shown in
Fig.~\ref{B:fig:modelB-pi}. The direct term and the $\pi^0\Lambda$, $K^+\pi^0$, and $K^+\Lambda$
rescattering contributions from internal emission is give by
\begin{align}
t_{\pi^0}^{(\text {int })}=\mathcal{C} \beta & \left\{-\frac{1}{\sqrt{6}}+\left[-\frac{1}{\sqrt{6}} G_{\pi^0 \Lambda} T_{\pi^0 \Lambda, \pi^0 \Lambda}+\frac{2}{3} G_{\eta \Lambda} T_{\eta \Lambda, \pi^0 \Lambda}\right]_{M_{\pi^0 \Lambda}}\right. \nonumber \\
& +\left[-\frac{1}{\sqrt{6}} G_{K^{+} \pi^0} T_{K^{+} \pi^0, K^{+} \pi^0}+\frac{2}{3} G_{K^{+} \eta} T_{K^{+} \eta, K^{+} \pi^0}\right]_{M_{K^{+} \pi^0}} \nonumber \\
& +\left[\frac{1}{2\sqrt{2}}\times2\times G_{\pi^0 p} T_{\pi^0 p, K^{+} \Lambda}+\frac{1}{2} G_{\pi^{+} n} T_{\pi^{+} n, K^{+} \Lambda}\right. \nonumber \\
& \left.\left.-\frac{1}{2 \sqrt{3}} G_{\eta p} T_{\eta p, K^{+} \Lambda}-\frac{1}{\sqrt{6}} G_{K^{+} \Lambda} T_{K^{+} \Lambda, K^{+} \Lambda}\right]_{M_{K^{+} \Lambda}}\right\} .
\label{B:eq:pi-int}
\end{align}
The corresponding external-emission contribution is
\begin{align}
t_{\pi^0}^{(\mathrm{ext})}
=\mathcal{C}\Bigg\{
&\bigg[
\frac{1}{\sqrt{2}}G_{K^-p}T_{K^-p,\pi^0\Lambda}
+\frac{1}{\sqrt{2}}G_{\bar{K}^0n}T_{\bar{K}^0n,\pi^0\Lambda}
+\frac{1}{3}G_{\eta\Lambda}T_{\eta\Lambda,\pi^0\Lambda}
\bigg]_{M_{\pi^0\Lambda}}
\nonumber\\
+&\left[
\frac{1}{\sqrt{3}}G_{K^0\pi^+}T_{K^0\pi^+,K^+\pi^0}
+\frac{1}{3}G_{K^+\eta}T_{K^+\eta,K^+\pi^0}
\right]_{M_{K^+\pi^0}}
\nonumber\\
+&\left[
\frac{1}{2}G_{\pi^+n}T_{\pi^+n,K^+\Lambda}
\right]_{M_{K^+\Lambda}}
\Bigg\}.
\label{B:eq:pi-ext}
\end{align}

In Eqs.~\eqref{B:eq:pi-int} and \eqref{B:eq:pi-ext}, the brackets correspond to the $\pi^0\Lambda$, $K^+\pi^0$, and $K^+\Lambda$ rescattering contributions, respectively.
%
%
The factor of two in the $\pi^0p$ term arises from the two identical $\pi^0$ mesons in the primary $\pi^0\pi^0p$ state, resulting in two equivalent contributions to the $\pi^0p$ rescattering amplitude.

The sum of these contributions gives
\begin{equation}
t'_{\pi^0} =
t_{\pi^0}^{(\mathrm{ext})}
+t_{\pi^0}^{(\mathrm{int})}.
\label{B:eq:totalpi}
\end{equation}

The momenta of the intermediate particles in each loop are denoted by $k$ and $P_{ij}-k$.
The $\Lambda X$, $K^+X$, and $K^+\Lambda$ interactions are
evaluated at $M_{13}$, $M_{23}$, and $M_{12}$, respectively.
The direct production term is included only once in the total decay amplitude for each channel.

\FloatBarrier
\subsubsection{\texorpdfstring{{$K^*(892)$ contribution}}{K*(892) contribution}}

{
In addition to the $S$-wave contributions, we consider the
$\Lambda_c^+\to\Lambda K^{*+}(892)\to\Lambda K^+\pi^0$
process. Taking into account
the $P$-wave decay of the $K^*(892)$ into $K\pi$ as depicted in Fig.~\ref{B:892Feymann}, 
\begin{figure*}[t]
\centering
\includegraphics[width=0.49\textwidth]{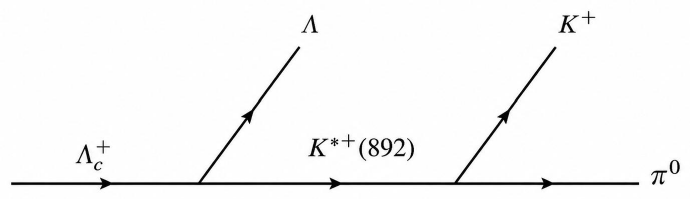}
\caption{Diagram representing the process $\Lambda_c^{+} \rightarrow \Lambda K^{*+}(892) \rightarrow \Lambda K^{+} \pi^0$.}
\label{B:892Feymann}
\end{figure*}
we introduce
the amplitude
\begin{equation}
t_{K^*}=\mathcal{D}e^{i\phi}
\frac{\bm{p}_\Lambda^*\cdot\bm{p}_{K^+}^*}
{M_{K^+\pi^0}^2-M_{K^*}^2+iM_{K^*}\Gamma_{K^*}},
\label{B:eq:Kstar}
\end{equation}
where $\mathcal{D}$ and $\phi$ are free parameters determining
the strength and relative phase of the $K^*(892)$ contribution,
respectively.
The momenta $\bm{p}_\Lambda^*$ and
$\bm{p}_{K^+}^*$ are evaluated in the $K^+\pi^0$ rest frame.
The momentum product gives the $P$-wave angular dependence in
our spin-independent approximation and can be written as
\begin{align}
\bm{p}_\Lambda^*\cdot\bm{p}_{K^+}^*
={}&\frac{1}{4}\bigg[M_{13}^2-M_{12}^2 +\frac{(\MC^2-m_\Lambda^2)(m_K^2-m_{\pi^0}^2)}{M_{23}^2}\bigg].
\label{B:eq:Kstar-momentum}
\end{align}
For the $K^{*+}(892)$, we fix the mass and width at
$M_{K^*}=891.67$~MeV and $\Gamma_{K^*}=51.4$~MeV
(see Ref.~\cite{ParticleDataGroup:2026mpi}).

The total amplitude for the $\pi^0$ mode becomes
\begin{equation}
t_{\pi^0}=t'_{\pi^0}+t_{K^*}\,.
\label{B:eq:totalpi}
\end{equation}
}

\subsection{Two-body amplitudes and numerical inputs}
The two-body interactions include the meson--baryon sectors with strangeness $S=-1$ and $S=0$, as well as the coupled $K\pi$--$K\eta$ meson--meson channels.
The charge channels, interaction potentials, and loop functions are presented below. The corresponding scattering amplitudes expressed in terms of $G_iT_{i,f}$.
\subsubsection{\texorpdfstring{$S=-1$: $\pi^0\Lambda$ and $\eta\Lambda$}{S=-1: pi Lambda and eta Lambda}}

For the $S=-1$ meson--baryon interaction we retain the ten charge
channels

\begin{gather}
 K^-p,\ \bar K^0n,\ \pi^0\Lambda,\ \pi^0\Sigma^0,\ \eta\Lambda,
 \ \eta\Sigma^0,\nonumber\\
 \pi^+\Sigma^-,\ \pi^-\Sigma^+,\ K^+\Xi^-,\ K^0\Xi^0.
 \label{B:eq:Sminus}
\end{gather}

{
The interaction is described by the leading-order
Weinberg--Tomozawa (WT) term. In the {{isospin-limit,}} the
transition potential is taken as~\cite{Oset:1997it,Jido:2003cb}
\begin{align}
 V_{ij}(W)={}&
 -\frac{C_{ij}}{4f^2}(2W-M_i-M_j)
 \sqrt{\frac{M_i+E_i(W)}{2M_i}}
 \sqrt{\frac{M_j+E_j(W)}{2M_j}},
 \label{B:eq:V}\\
 E_\ell(W)={}&\frac{W^2+M_\ell^2-m_\ell^2}{2W},
 \qquad \ell=i,j,\quad W=\sqrt{s},
 \nonumber
\end{align}
where $m_i$ and $M_i$ are the meson and baryon masses
in channel $i$, respectively. And $f=1.123 f_\pi$, $f_\pi=92.4$~MeV, the symmetric coefficients 
$C_{ij}$ are taken from~\cite{Oset:1997it}.

The meson--baryon loop function is evaluated in dimensional
regularization, following Eq. (6) of Ref.~\cite{Jido:2003cb}:
\begin{align}
 G_i(W)={}&\frac{2M_i}{16\pi^2}
 \bigg\{
 a_i(\mu)+\ln\frac{M_i^2}{\mu^2}
 +\frac{m_i^2-M_i^2+W^2}{2W^2}
       \ln\frac{m_i^2}{M_i^2}
 \nonumber\\
 &\quad+\frac{q_i(W)}{W}
 \left[
 \ln z_{i1}+\ln z_{i2}
 -\ln z_{i3}-\ln z_{i4}
 \right]
 \bigg\},
 \label{B:eq:G}
\end{align}
where
\begin{align}
 q_i(W)&=\frac{\lambda^{1/2}(W^2,M_i^2,m_i^2)}{2W},
 \nonumber\\
 z_{i1}&=W^2-(M_i^2-m_i^2)+2q_iW,\nonumber\\
 z_{i2}&=W^2+(M_i^2-m_i^2)+2q_iW,\nonumber\\
 z_{i3}&=-W^2+(M_i^2-m_i^2)+2q_iW,\nonumber\\
 z_{i4}&=-W^2-(M_i^2-m_i^2)+2q_iW,
 \label{B:eq:zlogs}
\end{align}
and
\[
 \lambda(x,y,z)=x^2+y^2+z^2-2xy-2xz-2yz.
\]

The subtraction constants are taken from Eq. (7) of
Ref.~\cite{Jido:2003cb}, with the scale fixed at
$\mu=630$~MeV. 
Their values are specified for each meson–baryon channel type, as listed in Eq.~\eqref{eq:ai-mu}.
\begin{equation}
\begin{aligned}
&a_{\bar K N}=-1.84,\quad a_{\pi\Sigma}=-2.00,\quad a_{\pi\Lambda}=-1.83,\\
&a_{\eta\Lambda}=-2.25,\quad a_{\eta\Sigma}=-2.38,\quad a_{K\Xi}=-2.67 .
\end{aligned}
\label{eq:ai-mu}
\end{equation}
}
And $T-$matrix is given by
\begin{align}
 T(W)&=[1-V(W)G(W)]^{-1}
 V(W).
 \label{B:eq:S0T}
\end{align}

\subsubsection{\texorpdfstring{$S=+1$: $K\pi$--$K\eta$}{S=+1: K pi and K eta}}
For the meson--meson interaction, we consider the three charge
channels
\begin{equation}
 K^+\pi^0,\qquad K^0\pi^+,\qquad K^+\eta.
 \label{B:eq:MMorder}
\end{equation}

The scattering matrix is obtained from
\begin{equation}
 T^{MM}(W)=[1-V^{MM}(W)G^{MM}(W)]^{-1}V^{MM}(W)\,,
 \label{B:eq:TMM}
\end{equation}
with the channels ordered as in Eq.~\eqref{B:eq:MMorder}.
The potential is taken from Appendix~A, Eqs.~(A.2)--(A.7), of
Ref.~\cite{Toledo:2020zxj}. Writing $s=W^2$, the elements are
\begin{align}
 V_{11}={}&-\frac1{4f^2}\left[-\frac{s}{2}+m_\pi^2+m_K^2
 -\frac{(m_\pi^2-m_K^2)^2}{2s}\right],\label{B:eq:MM11}\\
 V_{12}={}&-\frac1{2\sqrt2 f^2}\left[\frac{3s}{2}-m_\pi^2-m_K^2
 -\frac{(m_\pi^2-m_K^2)^2}{2s}\right],\label{B:eq:MM12}\\
 V_{22}={}&-\frac1{6f^2}\left[\frac{3s}{2}
 -\frac{3(m_\pi^2-m_K^2)^2}{2s}\right],\label{B:eq:MM22}\\
 V_{13}={}&\frac1{4\sqrt3 f^2}\bigg[\frac{3s}{2}-\frac76m_\pi^2
 -\frac12m_\eta^2-\frac13m_K^2 +\frac{3(m_\pi^2-m_K^2)(m_\eta^2-m_K^2)}{2s}\bigg],\label{B:eq:MM13}\\
 V_{23}={}&\sqrt2 V_{13},\label{B:eq:MM23}\\
 V_{33}={}&-\frac1{4f^2}\bigg[-\frac{3s}{2}-\frac23m_\pi^2+m_\eta^2+3m_K^2 -\frac{3(m_\eta^2-m_K^2)^2}{2s}\bigg],\qquad V_{ji}=V_{ij}.
 \label{B:eq:MM33}
\end{align}

The corresponding loop function is
\begin{align}
 G_i^{MM}(W)={}&\int_0^{q_{\max}}\frac{q^2\dd q}{2\pi^2}
 \frac{\omega_{i1}+\omega_{i2}}{2\omega_{i1}\omega_{i2}} \times\frac1{W^2-(\omega_{i1}+\omega_{i2})^2+i\epsilon},\nonumber\\
 \omega_{ia}={}&\sqrt{m_{ia}^2+q^2}.
 \label{B:eq:GMM}
\end{align}
We take $f=93$~MeV and $q_{\max}=600$~MeV, following
Ref.~\cite{Toledo:2020zxj}. 
To avoid a region where the amplitudes generated one not to accurate, we cut them adiabatically from a energy cut $M_\text{cut}$~\cite{Debastiani:2016ayp}.
For invariant masses above $M_{\rm cut}$, the rescattering contributions to the decay amplitudes are extrapolated according to
\begin{equation}
 [G_iT_{i,f}](W)=[G_iT_{i,f}](M_{\rm cut})
 e^{-\alpha(W-M_{\rm cut})},\quad W>M_{\rm cut}.
 \label{B:eq:MMtail}
\end{equation}
with $M_{\rm cut}=1100$~MeV and
$\alpha=0.0037$~MeV$^{-1}$, as in Eq.~(27) of
Ref.~\cite{Toledo:2020zxj}.

\subsubsection{\texorpdfstring{$S=0$: $K^+\Lambda$}{S=0: K Lambda}}
The $K^+\Lambda$ interaction is evaluated in the six charge
channels
\begin{equation}
 \pi^0p,\quad \pi^+n,\quad \eta p,\quad K^+\Lambda,\quad
 K^+\Sigma^0,\quad K^0\Sigma^+.
 \label{B:eq:S0order}
\end{equation}
In this order, the Weinberg--Tomozawa coefficients of the
charge-basis interaction~\cite{Sun:2019nyo} are

\begin{widetext}
\begingroup\small
\begin{equation}
 C_{ij}^{(S=0,Q=+1)}=
 \begin{pmatrix}
 0&\sqrt2&0&-\frac{\sqrt3}{2}&-\frac12&\frac{1}{\sqrt2}\\
 &1&0&-\sqrt{\frac32}&\frac{1}{\sqrt2}&0\\
 &&0&-\frac32&-\frac{\sqrt3}{2}&-\sqrt{\frac32}\\
 &&&0&0&0\\
 &&&&0&\sqrt2\\
 &&&&&1
 \end{pmatrix},
 \qquad C_{ji}=C_{ij}.
 \label{B:eq:S0Ccharge}
\end{equation}
\endgroup
\end{widetext}
{
The transition potential is given by
\begin{align}
V_{ij}(W)&=-\frac{C_{ij}}{4f_i f_j}
\left(k_i^0+k_j^0\right),\nonumber\\
k_i^0&=\frac{W^2+m_i^2-M_i^2}{2W}.
\label{B:eq:VS0}
\end{align}
The meson--baryon loop functions are evaluated with a three-momentum
cutoff,
\begin{equation}
G_i(W)=2M_i\int_0^{q_{\max}}\frac{q^2\dd q}{2\pi^2}
\frac{\omega_i+E_i}{2\omega_i E_i}
\frac{1}{W^2-(\omega_i+E_i)^2+i\epsilon},
\label{B:eq:GS0}
\end{equation}
where $\omega_i=\sqrt{m_i^2+q^2}$ and $E_i=\sqrt{M_i^2+q^2}$.
The decay constants are $f_\pi=93$~MeV, $f_\eta=1.30f_\pi$,
and $f_K=1.22f_\pi$, following Ref.~\cite{Sun:2019nyo}.
We take $q_{\max}=1000$~MeV for the three-momentum cutoff.

\subsection{Mass distributions}
After summing over the final spin and averaging over
the initial spin, the squared amplitudes are $|t_\eta|^2$ and
$|t_\pi|^2$. For $\Lambda_c^+\to\Lambda K^+X$, with
$X=\eta$ or $\pi^0$, the differential width is
\begin{align}
 \frac{\dd^2\Gamma_X}{\dd M_{\Lambda X}\,\dd M_{K\Lambda}}
 ={}&\frac{1}{(2\pi)^3}
 \frac{(2\MC)(2m_\Lambda)}{32\MC^3}\nonumber\\
 &\times (2M_{\Lambda X})(2M_{K\Lambda})
 \big|t_X\big|^2,
 \label{B:eq:double-unified}
\end{align}
where the baryon normalization is followed by Ref.~\cite{Song:2025eko}.
The invariant masses satisfy
\begin{equation}
 M_{\Lambda X}^2+M_{K\Lambda}^2+M_{K^+X}^2
 =\MC^2+m_\Lambda^2+m_K^2+m_X^2.
 \label{B:eq:masssum-unified}
\end{equation}
The three mass distributions are obtained by integrating over the
other independent invariant mass~\cite{Song:2026gnn}. At fixed
$M_{\Lambda X}$, the limits of $M_{K\Lambda}$ are
\begin{align}
 \left.(M_{K\Lambda}^2)_{\max/\min}\right|_{X=\eta}
 &=(E_\Lambda^*+E_K^*)_\eta^2
 -(p_\Lambda^*\mp p_K^*)_\eta^2,
 \label{B:eq:limitseta}\\
 \left.(M_{K\Lambda}^2)_{\max/\min}\right|_{X=\pi^0}
 &=(E_\Lambda^*+E_K^*)_{\pi^0}^2
 -(p_\Lambda^*\mp p_K^*)_{\pi^0}^2.
 \label{B:eq:limitspi}
\end{align}
The quantities marked with a star are evaluated in the rest frame of the $\Lambda X$ system,
\begin{align}
 E_\Lambda^*&=\frac{M_{\Lambda X}^2+m_\Lambda^2-m_X^2}
 {2M_{\Lambda X}}, &p_\Lambda^*&=\sqrt{(E_\Lambda^*)^2-m_\Lambda^2},\nonumber\\
 E_K^*&=\frac{\MC^2-M_{\Lambda X}^2-m_K^2}
 {2M_{\Lambda X}}, &p_K^*&=\sqrt{(E_K^*)^2-m_K^2}.
\end{align}
The limits for the other two projections are given in the Appendix.
All three distributions are evaluated with the same coherent amplitude
and integrate to the same partial width.


\section{RESULTS AND DISCUSSION}\label{sec:results}

The invariant-mass distributions of
$\Lambda_c^+\to\Lambda K^+\pi^0$ and
$\Lambda_c^+\to\Lambda K^+\eta$ are compared with the Belle and
Belle II measurements~\cite{Belle-II:2026min}. 
{The four
real production parameters $\mathcal C$, $\beta$, $\mathcal D$, and $\phi$
are determined from the fits. The parameters $\mathcal C$ and $\beta$
determine the strength of the external-emission source and the relative
strength of internal emission, respectively, while $\mathcal D$ and $\phi$
account for the strength and relative phase of the $K^*(892)$ contribution.}

The calculated distributions are integrated over the experimental
mass bins, with widths of $30$~MeV/$c^2$ for the $\pi^0$ mode and
$10$~MeV/$c^2$ for the $\eta$ mode. The normalized simulated
backgrounds are added bin by bin to the calculated signals for the
comparison with the candidate events.

{Four sets of production parameters are determined from
different invariant-mass distributions. In scheme A, the
$M_{\Lambda\eta}$ and $M_{\Lambda\pi^0}$ distributions are fitted
simultaneously, while the $K^+\Lambda$ and $K^+X$ mass
distributions are evaluated with the resulting parameters, where
$X=\eta$ or $\pi^0$. In scheme B, the $M_{K^+\Lambda}$ spectra
are fitted, and the $\Lambda X$ and $K^+X$ distributions are
evaluated. In scheme C, the $M_{K^+\eta}$ and $M_{K^+\pi^0}$
spectra are fitted, while the $\Lambda X$ and $K^+\Lambda$
spectra are calculated with the same parameters. In scheme D,
all six invariant-mass distributions are fitted simultaneously.
The fitted parameters are summarized in Table~\ref{tab:lambdac-fit-parameters}.}

\begin{table}[htp]
\caption{Production parameters obtained from the four choices of
fitted invariant-mass distributions. }
\label{tab:lambdac-fit-parameters}
\begin{ruledtabular}
\begin{tabular}{lccccc}
Scheme & $\beta$ & $\mathcal C\,[10^{-8}]$ &
{$\mathcal D\,[10^{-8}]$} &
{$\phi$ (rad)} & $\chi^2 /$ d.o.f. \\
\hline
A & {$-0.527808$} & {$1.828082$} & {$0.067611$} & {$2.317486$} & {$4.33$} \\
B & {$-0.526674$} & {$1.732782$} & {$0.102680$} & {$2.639708$} & {$3.01$} \\
C & {$-2.619586$} & {$0.424124$} & {$0.193609$} & {$2.834865$} & {$2.43$} \\
D & {$-0.517582$} & {$1.662714$} & {$0.125876$} & {$2.429307$} & {$3.48$} \\
\end{tabular}
\end{ruledtabular}
\end{table}

The invariant-mass distributions obtained with scheme A are shown
in Fig.~\ref{fig:lambdac-fit-A}. The $M_{\Lambda\eta}$
{The invariant-mass distributions show a significant enhancement near threshold.} {The $\eta\Lambda$ invariant-mass distribution exhibits above the threshold at approximately $1664$~MeV, with a peak near $1673$~MeV, and decreases with increasing invariant mass.} This is the region of
the $\Lambda(1670)$ resonance, which is strongly influenced by the
coupled $\bar K N$, $\pi\Sigma$, $\eta\Lambda$, and $K\Xi$
channels~\cite{Duan:2024okk}. The line shape close to threshold
reflects the $\eta\Lambda$ final-state interaction associated
with the $\Lambda(1670)$ resonance. 

The $M_{\Lambda\pi^0}$ distributions show a broad structure,
with a rapid variation near $1430$~MeV. This region covers
the $K^-p$ and $\bar K^0n$ thresholds at about $1432$~MeV and
$1437$~MeV, respectively. The isovector $\pi\Lambda$
interaction is coupled to $\bar K N$ and $\pi\Sigma$ and is
related to the $\Sigma^*(1430)$ region, where a cusp-like
structure is expected around the $\bar K N$
thresholds~\cite{Li:2024tvo}.

The $K^+\Lambda$ distributions probe the strangeness-zero,
$I=1/2$ meson--baryon interaction involving the $\pi N$,
$\eta N$, $K\Lambda$, and $K\Sigma$ channels. 
The $K\Sigma$ threshold close to
$1690$~MeV lies within the accessible mass region, and the
calculated $K^+\Lambda$ spectra exhibit broad structures. 
              
{The $K^+\eta$ invariant-mass distributions exhibit a broad peak near $1120$~MeV, associated with the coupled-channel $S$-wave $K\pi$--$K\eta$ interaction. 
{
In the $K^+\pi^0$ spectra, an enhancement is obtained in the region of
the $P$-wave $K^*(892)$ resonance~\cite{ParticleDataGroup:2026mpi}.
}
{
The $K^*(892)$ contribution also produces an enhancement
around $2060$~MeV in the $K^+\Lambda$ invariant-mass
distribution through its projection onto the three-body
phase space.
}

\begin{figure*}[t]
\centering
\includegraphics[width=0.98\textwidth]{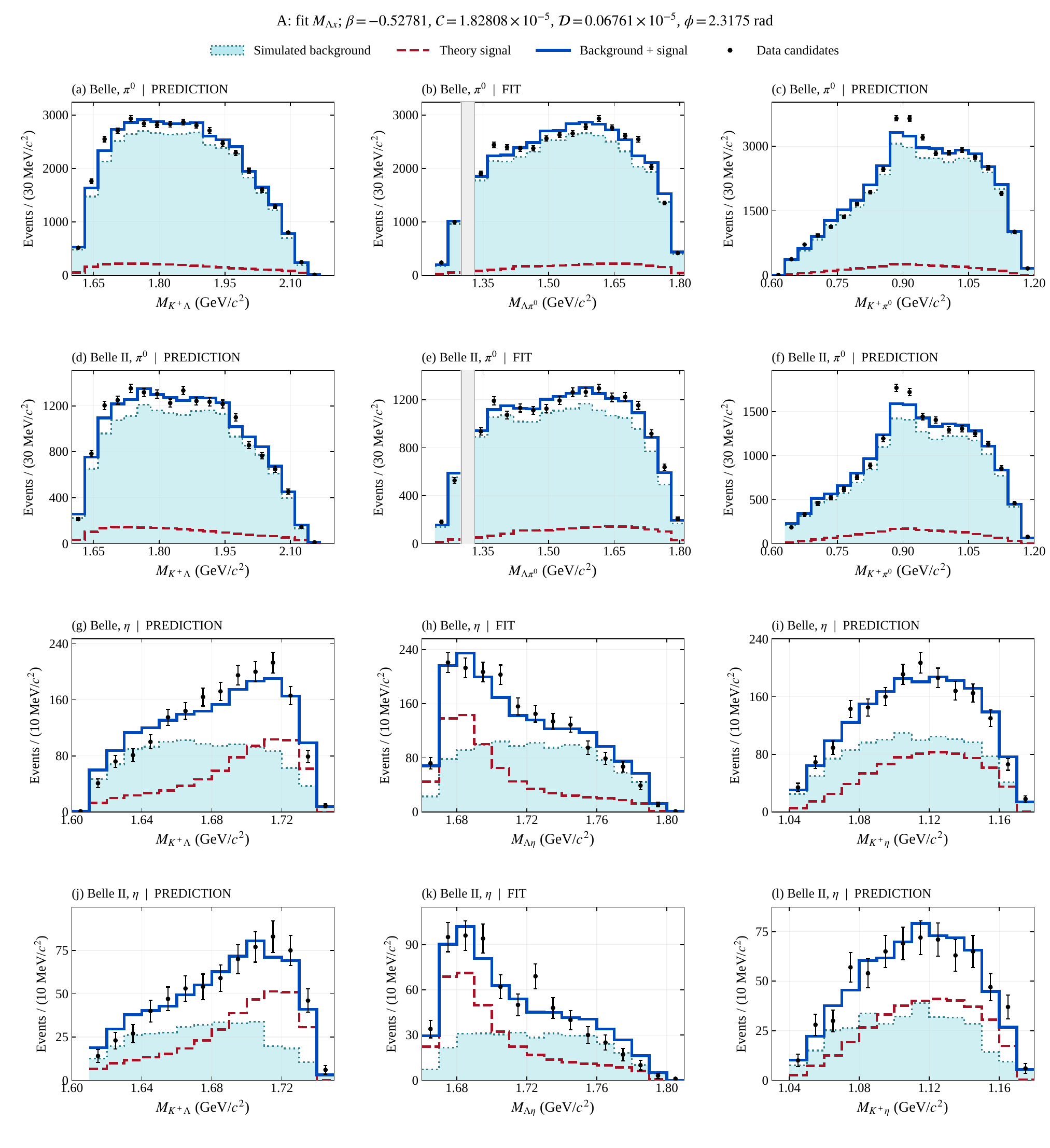}
\caption{Invariant-mass distributions for
$\Lambda_c^+\to\Lambda K^+\pi^0$ (upper two rows) and
$\Lambda_c^+\to\Lambda K^+\eta$ (lower two rows), compared with
the Belle and Belle II candidate event distributions~\cite{Belle-II:2026min} using scheme A.
The columns correspond to $M_{K^+\Lambda}$, $M_{\Lambda X}$, and
$M_{K^+X}$, with $X=\pi^0$ or $\eta$.
The {shaded histograms} represent the normalized
simulated backgrounds, the dashed curves show the calculated
signals, and the solid curves present the sum of the two
contributions.
{The calculated signal distributions have the same shape
for Belle and Belle II and are normalized separately to the corresponding
background-subtracted experimental event yields.}{
The shaded band in the $M_{\Lambda\pi^0}$ distributions
indicates the $\Xi^0$ veto region applied in the experiment.
}
In scheme A, the $M_{\Lambda X}$ distributions are fitted,
while the other mass spectra are evaluated with the resulting
parameters.}
\label{fig:lambdac-fit-A}
\end{figure*}

{The results obtained with schemes B and C are presented in
Figs.~\ref{fig:lambdac-fit-B} and \ref{fig:lambdac-fit-C},
respectively. In scheme B, the production parameters are determined
from the $K^+\Lambda$ distributions, while the $\Lambda X$ and
$K^+X$ spectra are evaluated. In scheme C, the $K^+X$
distributions are fitted, and the $\Lambda X$ and $K^+\Lambda$
spectra are calculated with the resulting parameters. The threshold behavior and broad structures in the invariant-mass distributions are similar for all three parameter sets.}{The threshold structures are retained in the different
schemes, although the relative strengths and mass dependence differ.
}}

\begin{figure*}[t]
\centering
\includegraphics[width=0.98\textwidth]{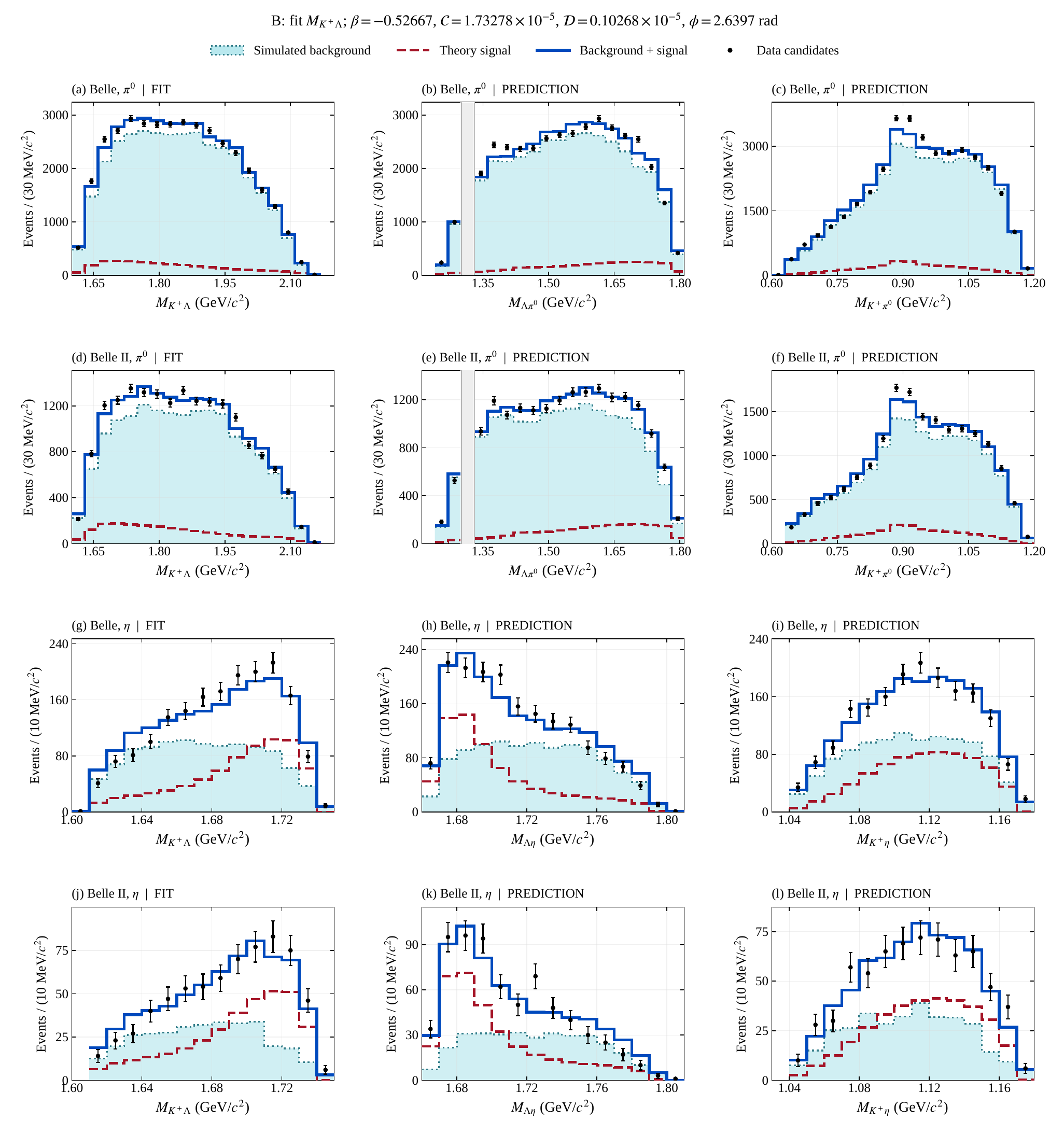}
\caption{Same as Fig.~\ref{fig:lambdac-fit-A}, but for scheme B.
The $K^+\Lambda$ invariant-mass distributions are fitted, and
the $\Lambda X$ and $K^+X$ spectra are evaluated with the resulting
production parameters.}
\label{fig:lambdac-fit-B}
\end{figure*}

\begin{figure*}[t]
\centering
\includegraphics[width=0.98\textwidth]{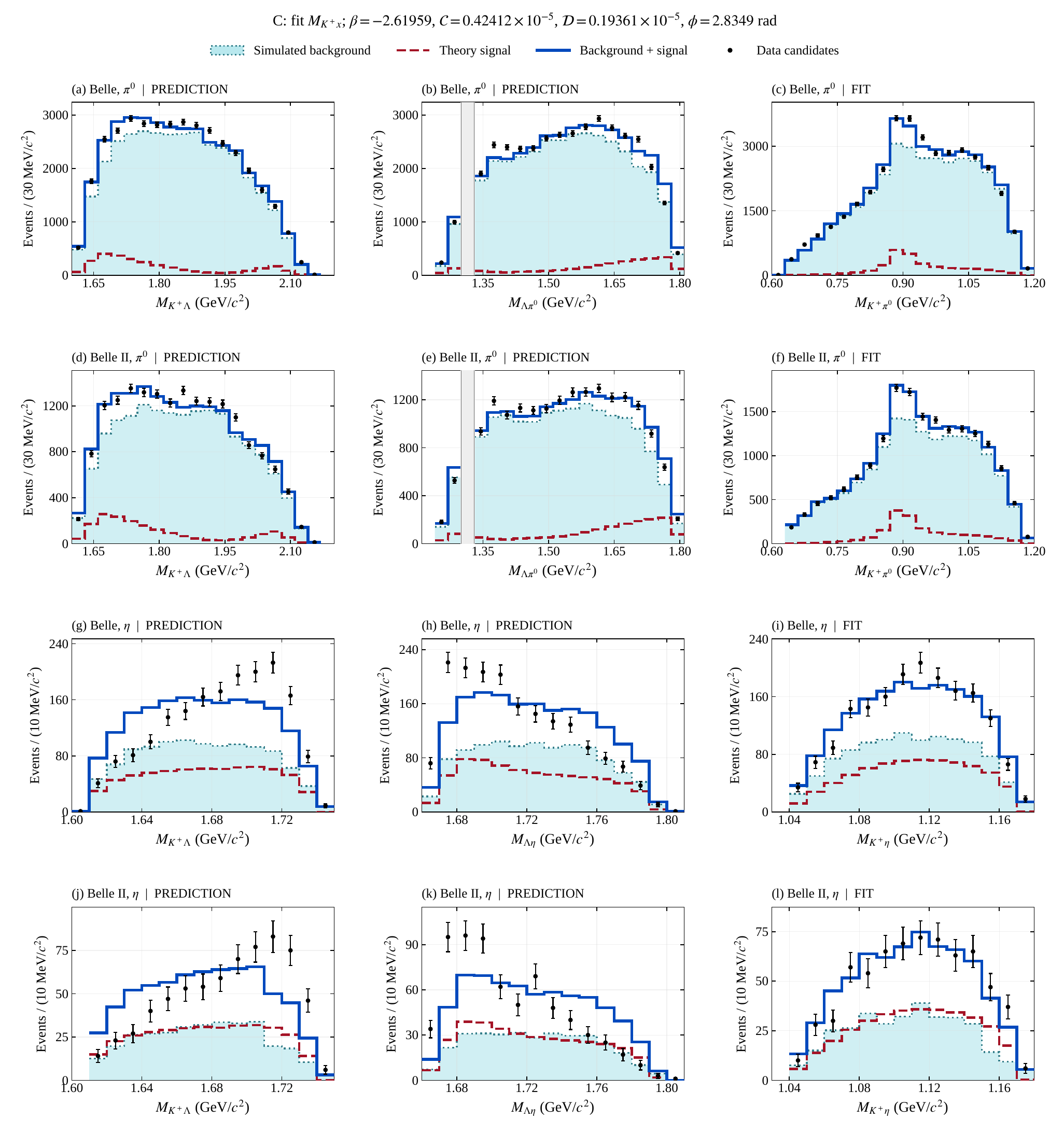}
\caption{Same as Fig.~\ref{fig:lambdac-fit-A}, but for scheme C.
The $K^+\eta$ and $K^+\pi^0$ distributions are fitted, while the
$\Lambda X$ and $K^+\Lambda$ spectra are calculated with the
resulting parameters.}
\label{fig:lambdac-fit-C}
\end{figure*}

{The distributions obtained with scheme D are shown in
Fig.~\ref{fig:lambdac-fit-D}. The
parameters are determined from all six invariant-mass projections.
{The enhancement in the $\Lambda\eta$ spectrum and the cusp-like
structure in the $\Lambda\pi^0$ spectrum remain in the simultaneous fit.
The fitted value of $\beta$ is close to those obtained in schemes A and B.
}}

\begin{figure*}[t]
\centering
\includegraphics[width=0.98\textwidth]{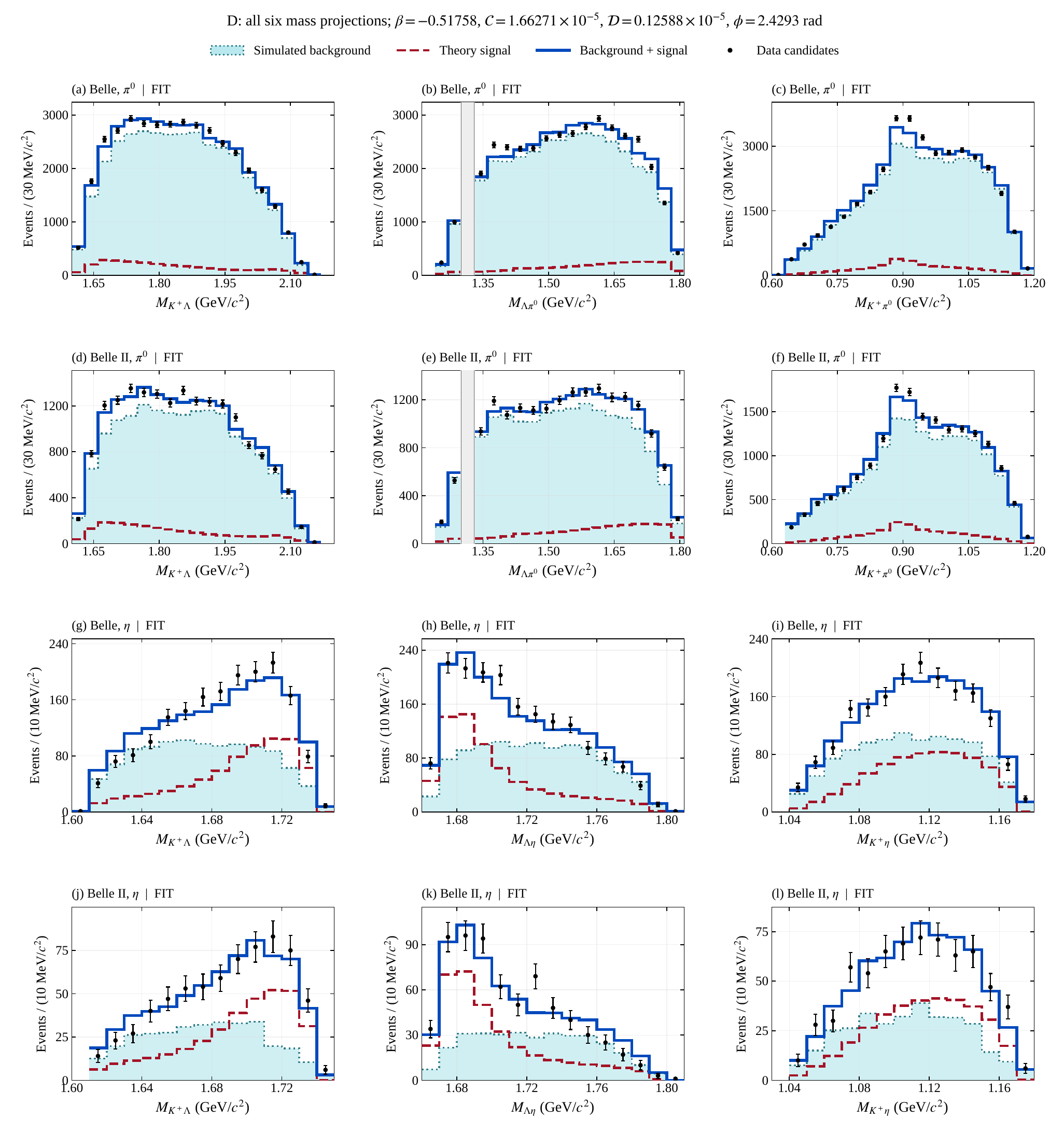}
\caption{Same invariant-mass distributions as in
Fig.~\ref{fig:lambdac-fit-A}, for scheme D. All six invariant-mass
projections are fitted with a common set of production parameters.}
\label{fig:lambdac-fit-D}
\end{figure*}

{To investigate the origin of the mass distributions, the
contributions from direct production and the external- and
internal-emission sources are evaluated separately.
Fig.~\ref{fig:lambdac-source-mechanisms} shows the complete
coherent signal together with the tree-level, external-emission,
and internal-emission contributions obtained with scheme A. 
Similar results are obtained with the other schemes. The
differential spectra are evaluated directly at $1$~MeV intervals without the simulated backgrounds. The
tree-level term represents direct production, whereas the
external- and internal-emission terms contain the corresponding
rescattering contributions.}

{For $\Lambda_c^+\to\Lambda K^+\eta$, the internal-emission
contribution exhibits a significant enhancement in the
$\Lambda(1670)$ region close to the $\eta\Lambda$ threshold.
The external-emission contribution is smaller, while the tree-level contribution produces a broad
distribution and is visible in the $K^+\Lambda$ and $K^+\eta$
projections. }

For $\Lambda_c^+\to\Lambda K^+\pi^0$, the external-emission contribution exhibits a broad invariant-mass distribution, with significant contributions to the $K^+\Lambda$ and $K^+\pi^0$ spectra.
The tree-level contribution also has a broad distribution. 
The internal-emission contribution exhibits a variation around the $\bar K N$  threshold
 in the $M_{\Lambda\pi^0}$
spectrum, associated with the $\Sigma^*(1430)$ region.
{The $K^*(892)$ contribution has a peak around $892$~MeV
in the $K^+\pi^0$ spectrum and gives rise to structures in the other
two mass projections.} 
%

\begin{figure*}[t]
\centering
\includegraphics[width=0.98\textwidth]{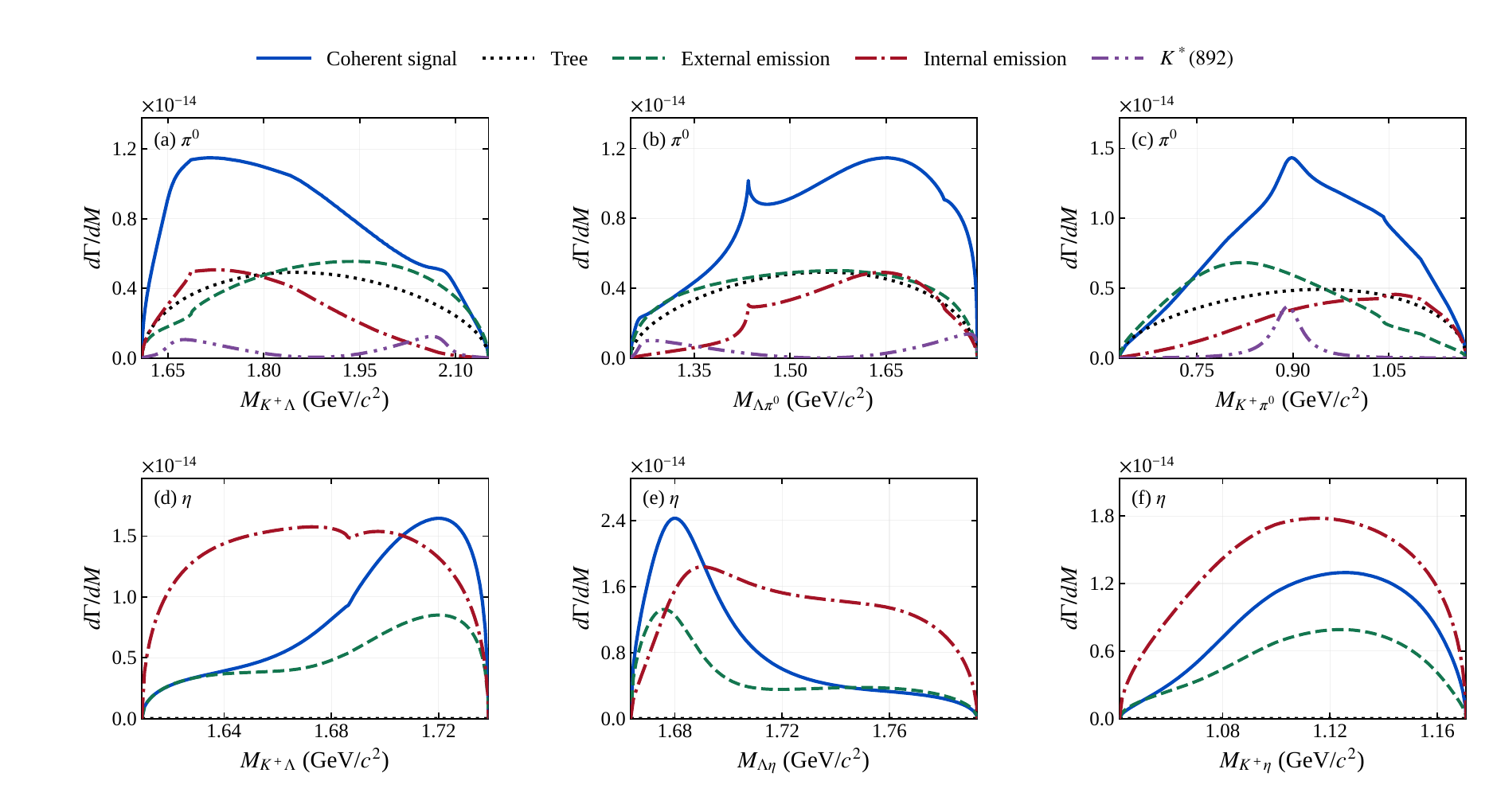}
\caption{{Invariant-mass distributions without background for scheme A for the
$\pi^0$ (upper row) and $\eta$ (lower row) decay modes. The columns follow
the order of Fig.~\ref{fig:lambdac-fit-A}. The blue solid, black dotted,
green dashed, dark-red dash-dotted, and purple curves show the coherent
signal, the direct tree-level contribution, the external- and
internal-emission contributions, and the $K^*(892)$ contribution,
respectively. The differential distributions are evaluated directly
at $1$~MeV intervals.}}
\label{fig:lambdac-source-mechanisms}
\end{figure*}


\section{CONCLUSION}\label{sec:conclusion}

{The decays $\Lambda_c^+\to\Lambda K^+\pi^0$ and
$\Lambda_c^+\to\Lambda K^+\eta$ have been studied by combining
the weak production sources with coupled-channel $S$-wave
final-state interactions. The interactions of the $\Lambda X$,
$K^+X$, and $K^+\Lambda$ subsystems, with $X=\pi^0$ or $\eta$,
are incorporated coherently into the decay amplitudes. The
resulting invariant-mass distributions are compared with the
Belle and Belle II measurements.}

{Four fitting schemes were considered, with the
production parameters determined from the $M_{\Lambda X}$,
$M_{K^+\Lambda}$, or $M_{K^+X}$ distributions, or from all six
mass projections simultaneously. In schemes A--C, the remaining
mass projections were calculated with the corresponding fitted
parameters. }
The fitted values of $\beta$ are all negative and are close to
one another in schemes A, B, and D, whereas scheme C gives a larger
magnitude of $\beta$ and a smaller value of $\mathcal C$. The threshold
structures are retained for the four parameter sets, although differences
in the descriptions of the measured distributions remain.

A pronounced enhancement close to the $\eta\Lambda$ threshold is 
obtained in the $M_{\Lambda\eta}$ distribution, reflecting the 
dynamics associated with the $\Lambda(1670)$. 
The $M_{\Lambda\pi^0}$ distribution shows a rapid variation 
around the $\bar{K}N$ threshold, 
related to the $\Sigma^*(1430)$ region.
{
The $K^+\Lambda$ invariant-mass distributions in both decay modes
exhibit broad structures associated with the coupled $\pi N$,
$\eta N$, $K\Lambda$, and $K\Sigma$ channels.
The $K\Sigma$ threshold near $1690$~MeV lies within
the accessible mass region.
The $K^+\eta$ distributions exhibit a broad peak near
$1120$~MeV, reflecting the coupled-channel $S$-wave
$K\pi$--$K\eta$ interaction.
}
{By phenomenologically including the $K^{*+}(892)\Lambda$ production contribution, in which the $K^{*+}(892)$ decays into $K^+\pi^0$ via a $P$-wave, we obtain an enhancement around 892 MeV in the $K^+\pi^0$ invariant mass spectrum, thereby improving the agreement with the experimental data.}
%

{The tree-level, external-emission, and internal-emission
contributions exhibit different mass dependence in the two
decay modes. The internal-emission contribution is particularly
important in the $\Lambda(1670)$ region of the $\eta$ channel,
whereas the external-emission contribution is more prominent over
broad regions of the $\pi^0$ spectra. 
The results reproduce the threshold structures and overall features of the measured invariant-mass distributions.
More differential experimental information would
provide further constraints on the production mechanisms and the
coupled-channel final-state interactions.}

\section*{Acknowledgments}
We wish to express our sincere gratitude to Prof. Eulogio Oset for his valuable comments and suggestions on this work.
This work is partly supported by the
National Natural Science Foundation of China (NSFC)
under Grants No. 12405089, and by the China Postdoctoral Science Foundation under Grant No. 2022M720360
and No. 2022M720359. J. Song would also like to thank the support from the Hainan Provincial Excellent Talent Team under the “Four Talents” Gathering Program of Hainan Province.

\section*{Appendix: Integration limits for the remaining projections}
\label{app:limits}
The integration limits are determined from the two-body kinematics in the corresponding rest frame, as in Eqs.~\eqref{B:eq:limitseta} and \eqref{B:eq:limitspi}. 

\subsection{\texorpdfstring{$\Lambda_c^+\to\Lambda K^+\eta$}{Lambda K+ eta}}
At fixed $M_{K\Lambda}$, use the $K^+\Lambda$ rest frame:
\begin{align}
 E_\Lambda^*&=\frac{M_{K\Lambda}^2+m_\Lambda^2-m_K^2}{2M_{K\Lambda}},
 &p_\Lambda^*&=\sqrt{(E_\Lambda^*)^2-m_\Lambda^2},\nonumber\\
 E_\eta^*&=\frac{\MC^2-M_{K\Lambda}^2-m_\eta^2}{2M_{K\Lambda}},
 &p_\eta^*&=\sqrt{(E_\eta^*)^2-m_\eta^2}.
 \label{eq:eta-KL-energies}
\end{align}
\begin{equation}
 (M_{\eta\Lambda}^2)_{\max/\min}
 =(E_\Lambda^*+E_\eta^*)^2-(p_\Lambda^*\mp p_\eta^*)^2.
 \label{eq:eta-KL-limits}
\end{equation}

\smallskip
At fixed $M_{K^+\eta}$, use the $K^+\eta$ rest frame:
\begin{align}
 E_\eta^*&=\frac{M_{K^+\eta}^2+m_\eta^2-m_K^2}{2M_{K^+\eta}},
 &p_\eta^*&=\sqrt{(E_\eta^*)^2-m_\eta^2},\nonumber\\
 E_\Lambda^*&=\frac{\MC^2-M_{K^+\eta}^2-m_\Lambda^2}{2M_{K^+\eta}},
 &p_\Lambda^*&=\sqrt{(E_\Lambda^*)^2-m_\Lambda^2}.
 \label{eq:eta-Keta-energies}
\end{align}
\begin{equation}
 (M_{\eta\Lambda}^2)_{\max/\min}
 =(E_\eta^*+E_\Lambda^*)^2-(p_\eta^*\mp p_\Lambda^*)^2.
 \label{eq:eta-Keta-limits}
\end{equation}

\subsection{\texorpdfstring{$\Lambda_c^+\to\Lambda K^+\pi^0$}{Lambda K+ pi0}}
At fixed $M_{K\Lambda}$, use the $K^+\Lambda$ rest frame:
\begin{align}
 E_\Lambda^*&=\frac{M_{K\Lambda}^2+m_\Lambda^2-m_K^2}{2M_{K\Lambda}},
 &p_\Lambda^*&=\sqrt{(E_\Lambda^*)^2-m_\Lambda^2},\nonumber\\
 E_{\pi^0}^*&=\frac{\MC^2-M_{K\Lambda}^2-m_{\pi^0}^2}{2M_{K\Lambda}},
 &p_{\pi^0}^*&=\sqrt{(E_{\pi^0}^*)^2-m_{\pi^0}^2}.
 \label{eq:pi-KL-energies}
\end{align}
\begin{equation}
 (M_{\pi^0\Lambda}^2)_{\max/\min}
 =(E_\Lambda^*+E_{\pi^0}^*)^2-(p_\Lambda^*\mp p_{\pi^0}^*)^2.
 \label{eq:pi-KL-limits}
\end{equation}

\smallskip
At fixed $M_{K^+\pi^0}$, use the $K^+\pi^0$ rest frame:
\begin{align}
 E_{\pi^0}^*&=\frac{M_{K^+\pi^0}^2+m_{\pi^0}^2-m_K^2}{2M_{K^+\pi^0}},
 &p_{\pi^0}^*&=\sqrt{(E_{\pi^0}^*)^2-m_{\pi^0}^2},\nonumber\\
 E_\Lambda^*&=\frac{\MC^2-M_{K^+\pi^0}^2-m_\Lambda^2}{2M_{K^+\pi^0}},
 &p_\Lambda^*&=\sqrt{(E_\Lambda^*)^2-m_\Lambda^2}.
 \label{eq:pi-Kpi-energies}
\end{align}
\begin{equation}
 (M_{\pi^0\Lambda}^2)_{\max/\min}
 =(E_{\pi^0}^*+E_\Lambda^*)^2-(p_{\pi^0}^*\mp p_\Lambda^*)^2.
 \label{eq:pi-Kpi-limits}
\end{equation}

\bibliography{refs}
\end{document}